\documentclass[letterpaper]{article}
\usepackage[preprint]{aaai2027}
\usepackage[hyphens]{url}
\usepackage{graphicx}
\usepackage{natbib}
\usepackage{caption}
\usepackage{booktabs,array,tabularx,amsmath,amssymb}
\newcolumntype{Y}{>{\raggedright\arraybackslash}X}
\title{Cancellation Is Not Reclamation:\\Cleanup Ownership and Resource Accounting in Software-Agent Evaluation}
\author{You Liu, Quanchao Lu}
\affiliations{}
\begin{document}
\maketitle
\begin{abstract}
Software-agent evaluation depends on execution environments that preserve task state, release resources after interruption, and expose interpretable costs. We compare 15 execution components and eight measurement cases using an operation-level contract record that connects observed events and resource boundaries to engineering decisions. A controlled OpenSandbox Docker study independently reproduces and extends previously reported cancellation retention. In 18 main trials, all 12 normal-destroy and known-ID controls issued SDK deletion and showed container absence at the first post-return check. All six creates cancelled after backend acceptance but before ID delivery retained containers beyond 30 seconds. Finite-lifetime targets were reclaimed by expiry; manual-lifetime targets were removed administratively after observation. A separate default-lifetime check measured expiry reclamation around 600 seconds. The comparison also shows how faster acquisition can accompany greater reserved capacity, and why rollout speedup differs from full-cycle speedup. A six-field checklist connects these findings to evaluation validity, task success, lifecycle events, and resource accounting for software-agent harnesses.
\end{abstract}

\section{Introduction}
A SWE-bench-style harness checks out a repository, applies a candidate patch, runs tests, and interprets a verifier. Concurrent evaluations also allocate environments, cancel overdue requests, and reuse prepared state. Retained containers consume the next task's capacity; incomplete resets or changing dependencies alter its starting conditions. Harness authors need to know which lifecycle event completes cleanup, which state is restored, and which resources belong in the evaluation cost.

Our cancellation probe makes one boundary concrete: all 12 normal-destroy/known-ID controls issued SDK deletion and showed container absence at the first post-return check, while all six withheld-ID targets remained beyond 30\,s. The caller completed cancellation with \texttt{CancelledError}; the remote allocation remained. Identifier delivery determines the tested SDK cleanup path, and lifetime policy determines the subsequent reclamation path.

We ask: \emph{Which reliability and efficiency conclusions do existing measurements of agent execution environments support?} An operation-level contract record connects a specific question to its state domain, responsible component, acknowledgement, failure window, postcondition, and supporting evidence. This lets a harness author distinguish a useful observation from the additional measurement needed for a different decision.

Resource accounting supplies a second example. Sandman's warm pool shortens grading acquisition but reserves 2.46 times the sandbox vCPU-hours, including idle capacity \citep{s01}. This is the equal-weight mean of three paired pool-on/pool-off ratios. The acquisition result informs a latency decision; evaluation cost additionally depends on the valid results delivered. These distinctions matter for benchmark execution and agentic reinforcement learning (RL), where repeated creation, branching, and grading amplify retained allocations and idle reservations.

We make three contributions:
\begin{enumerate}
\item \textbf{Evidence-based contract analysis.} A versioned operation-level record applied to 15 execution components and eight measurement cases links state scope, lifecycle responsibility, and accounting boundaries to specific engineering conclusions.
\item \textbf{Independent reproduction and extension.} An 18-trial OpenSandbox Docker study isolates identifier delivery with known-ID controls and follows reclamation under finite and manual lifetimes. A separate three-trial check measures the SDK's default 600\,s lifetime.
\item \textbf{Reusable evaluation reporting.} A six-field checklist and worked resource ledger record valid evaluations, task outcomes, lifecycle events, and allocated resources together.
\end{enumerate}
We introduce the record, present the cancellation probe, and apply its lessons to measurement and evaluation reporting before describing the review method and closest work.

\section{Execution Contracts}
An execution contract records the operation and the postcondition needed by its caller:
\[
 C=(o,D,\omega,\alpha,F,Q),
\]
where $o$ is the operation, $D$ its state domain, $\omega$ the responsible owner or transfer rule, $\alpha$ its acknowledgement, $F$ the failures considered, and $Q$ the required postcondition. Version, source or observation, configuration, and measurement endpoint make the record inspectable. \emph{Ownership} means responsibility for tracking, finishing, or reclaiming accepted work.

A runtime executes processes; a fleet controller admits and reclaims capacity; a harness coordinates calls and retries; task services hold external state; a verifier interprets outcomes. Table~\ref{tab:systems} compares their state scopes and cleanup responsibilities. For \texttt{destroy}, request acceptance and confirmed resource absence are distinct events. The probe tests $Q_{30}$: resource absence within 30\,s of caller terminal return, with the unrelated sentinel intact. As a bounded temporal target,
\[
 \mathrm{terminal}(x)\Rightarrow
 \mathbf{F}_{[0,30\,\mathrm{s}]}\,\mathrm{absent}(x),
\]
where $\mathbf{F}$ means ``eventually'' within the stated interval. The target gives the observer a deadline and identifies the remaining cleanup obligation.

The record applies design by contract \citep{s26}, retry identities \citep{s31}, compensation \citep{s27}, and durable execution \citep{s32} to agent-harness operations. For a named inference, \emph{blocking} (B) identifies a missing prerequisite; \emph{limiting} (L) identifies a portability restriction.

\section{Cancellation Probe}
\begin{figure*}[t]
\centering
\includegraphics[width=\textwidth]{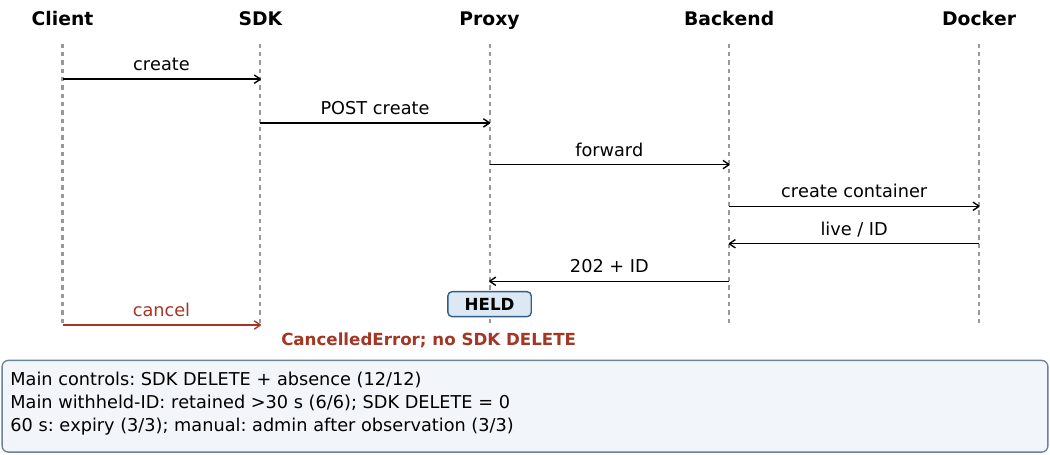}
\caption{Sequence for withheld-ID cancellation: the proxy retains the backend's completed \texttt{202} response, and the SDK terminates before learning the container ID. The summary covers all 18 main trials; the three default-lifetime checks are separate.}
\label{fig:cancel}
\end{figure*}

We cancel the client after the backend has created the container but before the SDK receives its identifier (\emph{withheld-ID}). The normal and known-ID paths are controls. Figure~\ref{fig:cancel} shows the interrupted response and the outcomes of all 18 main trials; Tables~\ref{tab:windows} and~\ref{tab:fullrecord} connect them to the contract and prior evidence.
\begin{table}[t]
\centering\small
\setlength{\tabcolsep}{2.5pt}
\begin{tabular}{@{}llrrl@{}}
\toprule Path & Lifetime & \shortstack{SDK DELETE\\issued} & \shortstack{Retained\\$>30$\,s} & \shortstack{Removed\\by} \\\midrule
Normal & 60 s & 3/3 & 0/3 & SDK \\
known-ID & 60 s & 3/3 & 0/3 & SDK \\
withheld-ID & 60 s & 0/3 & 3/3 & TTL \\
Normal & None & 3/3 & 0/3 & SDK \\
known-ID & None & 3/3 & 0/3 & SDK \\
withheld-ID & None & 0/3 & 3/3 & Admin* \\
\bottomrule
\end{tabular}\normalsize
\caption{Main campaign: 18 trials, three per cell. Counts record SDK deletion requests and target retention beyond 30\,s after caller terminal return. *Manual targets were observed through the horizon, then removed administratively.}
\label{tab:c01results}
\end{table}

\begin{table}[t]
\centering
\begin{tabularx}{\columnwidth}{@{}p{.23\columnwidth}YY@{}}
\toprule Window & Sandman: author-run trials & OpenSandbox: code / probe \\\midrule
Caller interrupted & Retained owner & Known-ID: native kill attempt \\
Create awaiting ID & Nonce lookup tested & Probe: lifetime-dependent reclamation \\
Delete reply lost & Owned retries; exit limits & Static backend/TTL paths \\
\bottomrule
\end{tabularx}
\caption{Evidence types and operation windows stay explicit. The source-authored Sandman trials and our cancellation probe use different backends and schedules.}
\label{tab:windows}
\end{table}

Sandman observed retained OpenSandbox sandboxes after 191 of 215 cancelled creates on Kubernetes with a four-hour lifetime \citep[Sec.~5.3, App.~D]{s01}. Our independent Docker reproduction extends that observation with known-ID controls and follow-through to finite, manual, and default-lifetime reclamation. The engineering result is the interval between completed client cancellation and remote absence, and the policy that ends it.

\subsection{Experimental Setup}
The three paths differ in identifier delivery and terminal event:
\begin{center}\small
\begin{tabularx}{\columnwidth}{@{}lY@{}}
\toprule Path & Action and terminal event \\\midrule
normal & Create/readiness, then explicit SDK destroy. \\
known-ID & Deliver ID; cancel initialization at the first endpoint GET. \\
withheld-ID & Hold the completed create response; cancel the waiting SDK task. \\
\bottomrule
\end{tabularx}\end{center}
We tested the pinned OpenSandbox Python SDK and lifecycle HTTP API with the actual Docker backend \citep{s15}. A loopback proxy gates responses; an ownership-scoped Docker perimeter limits discovery/mutations, caps resources, and records native expiry while preserving the SDK cleanup branch. A digest-pinned Linux/amd64 Python image and official execd binary run on Docker Desktop with a Darwin host. Targets use 1 CPU/256\,MiB caps; a distinct 0.1 CPU/128\,MiB sentinel checks container identity and marker preservation.

The main study crosses three paths---normal destroy, known-ID cancellation, and withheld-ID cancellation---with lifetime 60\,s or \texttt{timeout=None} (manual cleanup). Each cell has three repetitions, giving 18 main trials in a fixed shuffled order (seed 20261115). Injection is deterministic; three repetitions per cell check the mechanism rather than estimate its frequency. The proxy receives upstream \texttt{202}, confirms a live target, and withholds all response bytes. One cancellation of the pending SDK task returns \texttt{CancelledError}; downstream transport closure precedes gate release. The 120\,s management timeout (SDK default: 30\,s) places the driver's 45\,s gate-wait budget inside the HTTP request budget, leaving the interruption to explicit cancellation. Default SDK retries permit classified pre-send retries and treat cancellation as terminal \citep{s15}. The 60\,s clock starts at backend creation.

We observe exact target absence, including stopped objects, and check sentinel identity and markers. An early campaign stopped after five valid trials at an observer list/inspect race; we required exact-label read-back to confirm absence and reran all 18 trials. Superseded records, the amended rule, and clock diagnostics are preserved in the package (\texttt{PROTOCOL\_DETAILS.md}). Manual targets are followed for at least 30\,s after cancellation; finite targets until absence or expiry plus 15\,s.

\subsection{Results}
\textbf{SDK deletion and backend expiry complete different cleanup obligations.} All 18 main trials produced valid records, one accepted create per trial, and complete trial accounting. In the six withheld-ID cases, SDK DELETE count was zero. All three 60\,s targets were later reclaimed by native expiry, with logged callbacks and tagged removals; their removal brackets were 58.42--58.89\,s after cancellation return. Lifetime starts at backend creation, before cancellation returns, so a 60\,s lifetime leaves about 58\,s on this clock. The three manual-lifetime targets remained through the declared horizon and were then removed by separately logged administrative actions. Sentinel markers passed throughout; final stopped-server inventories were empty.

\paragraph{Worked decision: cancellation or reclamation.}
A harness author choosing a completion signal needs two observations. \texttt{CancelledError} establishes local termination; exact-resource read-back establishes remote absence. The SDK uses the delivered identifier, while expiry acts on the backend's tracked resource. Our controls and withheld-ID trials show why this distinction matters: prompt caller termination can coexist with retained allocation. The record assigns each event its owner and postcondition, including the retained interval in the resource budget until expiry or confirmed deletion.

\paragraph{Additional default-lifetime check ($n=3$).}
Omitting the SDK lifetime argument exercises its 600\,s default. All three sequential checks ended in native expiry, with zero SDK DELETE and zero target administration. Conservative absence intervals, measured from server \texttt{createdAt} and rounded outward, were:
\begin{center}\small
\begin{tabular}{@{}lcc@{}}
\toprule Trial & Absence interval (s) & Removed by \\\midrule
1 & [600.17, 600.50] & Native expiry \\
2 & [600.14, 600.55] & Native expiry \\
3 & [599.94, 600.27] & Native expiry \\
\bottomrule
\end{tabular}\end{center}
The first two intervals lie beyond 600\,s; the third straddles it. These three checks remain separate from the 18 main trials. Expiry is the policy target; observed absence is the completion event.

\paragraph{Measured retention and capacity accounting.}
The largest outward-rounded absence upper endpoint, 600.55\,s, multiplied by the fixed 1 CPU/256\,MiB target caps gives 600.55 CPU-s and 150.14 GiB-s (rounded upward). This capacity-time ledger covers configured limits over the observed lifetime. Supporting services receive their own entries, so the report connects reclamation timing to its declared resource boundary.

\begin{center}
\setlength{\fboxsep}{5pt}
\fbox{\begin{minipage}{\dimexpr\columnwidth-2\fboxsep-2\fboxrule\relax}
\textbf{Recommendations for harness authors}
\begin{enumerate}
\setlength{\itemsep}{2pt}
\setlength{\parskip}{0pt}
\item Log cancellation return and confirmed remote reclamation as separate timestamps; include retained resources between them.
\item Choose an explicit lifetime policy and name its reclamation owner; record expiry and confirmed absence.
\item \emph{Proposed design.} Register create intents before sending and retain a stable identity or backend lookup for accepted-but-unidentified work.
\item Record evaluation validity, task success/reward, and infrastructure status separately; preserve missing and censored outcomes.
\end{enumerate}
\end{minipage}}
\end{center}

The experiment motivates the reporting and design recommendations above. We next apply the same lifecycle accounting to eight reported measurement cases.

\begin{table}[t]
\centering\small
\begin{tabularx}{\columnwidth}{@{}p{.23\columnwidth}Y@{}}
\toprule Field & Cancellation probe contract \\\midrule
Question / version & Cancellation versus reclamation; server/SDK \texttt{e65472623417}, \texttt{sandbox.py:759--870} \citep{s15}. \\
Operation / domain & Interrupt accepted initialization; observe the exact Docker container, including stopped objects. \\
Owner / ack & SDK deletes identified targets; backend expiry reclaims finite-lifetime targets. Record caller return and remote absence separately. \\
Failure / target & Hold completed \texttt{202} before ID delivery; test $Q_{30}$ and sentinel preservation against known-ID/destroy controls. \\
Evidence & 18 trials, three per cell; HTTP logs, exact-target observations, expiry callbacks, and sentinel markers. \\
Decision / boundary & Withheld-ID allocations persist beyond 30\,s; expiry or post-observation administration ends retention. \\
\bottomrule
\end{tabularx}\normalsize
\caption{Operation-level record for the cancellation probe. Full protocol fields accompany the reproducibility package.}
\label{tab:fullrecord}
\end{table}

\begin{table*}[t]
\centering\small
\begin{tabularx}{\textwidth}{@{}p{.17\textwidth}p{.12\textwidth}p{.18\textwidth}p{.19\textwidth}Y@{}}
\toprule Component & State scope & Cleanup owner & Reported endpoint & Accounting evidence \\\midrule
Sandman \citep{s01} & F*, P* & Provider / pool & Grading acquisition & Reserved vCPU-hours incl. idle \\
DSec \citep{s02} & F, P, M & Fleet / TTL & Layer/image loading & Peak and integrated host memory \\
CUA-Sandbox \citep{s03} & F*, P*, ? & Lease / runtime & Adapter/task-specific & Active-env sweeps; budgeted training \\
BunshinRL \citep{s04} & F, P, M & Workspace runtime & Fork / reconstruction & Memory/fork; changed OOM baseline \\
Planarian \citep{s05} & F, P, M, R* & Statepoint / proxies & Snapshot/restore/fork & Trace and primitive overhead \\
AgentFly \citep{s06} & H, ? & Scoped pool & Task/rollout execution & Pool size; framework throughput \\
Aries \citep{s07} & H, ? & Backend-specific & Trajectory/tool timing & Utilization; analytical billing \\
SpecBox \citep{s08} & ? & Scheduler & Acquisition / execution & Tail/load/resource studies \\
HAL \citep{s09} & H, ? & Harness / provisioner & Task setup/evaluation & Evaluation/log denominators \\
AgentGym-RL \citep{s10} & ? & Env service / trainer & Episode/reset interface & Task/learning outcomes \\
AWorld \citep{s11} & H, ? & Controller; ack ? & Rollout / training cycle & Sequential vs distributed; fleet ? \\
Agent Lightning \citep{s12} & H, ? & Job reconciler & Job/trajectory eligibility & Training/data-validity outcomes \\
GKE RL packet \citep{s13,s14} & F*, P* & Run / fleet & Report: command; code: pod & Upfront warming; mean/max latency \\
AgentENV \citep{s25} & F, P, M & Lease / daemon & Batch harness / resume & Preparation excluded; tests inspected \\
OpenSandbox \citep{s15} & F*, P*, M* & SDK-ID / backend TTL & Endpoint, health, restore & Runtime/SDK intervals; cancellation probe \\
\bottomrule
\end{tabularx}\normalsize
\caption{State domains identified in the selected operational evidence: F files; P processes/sessions; M runtime memory; R external-service effects; H harness/job/trajectory state. A star restricts the immediately preceding domain; ``?'' leaves delegated or unresolved environment scope open. Unlisted domains remain unassessed. Codes describe scope; correctness evidence is recorded separately.}
\label{tab:systems}
\end{table*}

\begin{table*}[t]
\centering\small
\begin{tabularx}{\textwidth}{@{}p{.40\textwidth}YY@{}}
\toprule Reported & You can conclude & To conclude more, measure \\\midrule
M1: Rollout Tax \citep[Secs.~3--4, Fig.~2]{s16}. In the authors' T0 minimal-command configuration, median startup is 17.9\,s for the cloud VM and 0.162\,s for the hosted sandbox (about 110$\times$); T2 \texttt{python/attrs}: 33.9\,s versus 18.0\,s (1.88$\times$). Worker-hours are projected. & Startup benefit varies with workload and preparation (L). & Match backend configurations and include failed attempts for ranking; measure the training endpoint for training savings. \\
M2: Sandman \citep[Sec.~5.4, App.~E]{s01}. Warm pools shorten acquisition and reserve 2.46 times the sandbox vCPU-hours, including idle; steady-step gain is inconclusive. & Prewarming buys acquisition latency with greater reserved capacity. & Join lifecycle resource totals to valid completions for cost/evaluation; add repeated quality endpoints for cost-to-quality (B). Other workloads test portability (L). \\
M3: DSec \citep[Secs.~8.1, 8.4]{s02}. Shared virtio-pmem/DAX reduces peak host memory by 40.2\%; guest DAMON plus balloon free-page reporting reduces integrated host memory by 21.2\%. & The mechanisms reduce distinct peak and time-integrated memory quantities. & Join active/idle/suspended counts to valid outcomes to assess useful concurrency; distinguish controlled and production populations. \\
M4: GKE \citep{s13,s14}. Mean first command: raw pods 44--85\,s, warmed SDK 1.1--8.8\,s; maximum 450\,s versus under 10\,s. & The warmed SDK configuration has lower mean/maximum first-command latency. & Collect tail samples to estimate P99 (B) and account for preparation before the measured window. \\
M5: Aries \citep[Sec.~4.3]{s07}. Snapshot-policy costs use analytical pricing replay; controlled and production samples are separate. & Replay estimates customer bills. & Measure native timing, state correctness, and policy charges to compare realized policy benefits. \\
M6: AWorld \citep[Table~2]{s11}. Sequential/distributed rollout: 7695/525\,s (reported 14.6$\times$; calculated 14.66). Full cycle: 7839/669\,s (11.72$\times$); training takes 144\,s in both. & Rollout and full-cycle speedups answer different endpoint questions. & Match parallel baselines and resources to attribute gains to a sandbox mechanism or report resource-normalized gain. \\
M7: AgentFly \citep[Sec.~4.2, Tables~5--6]{s06}. Framework comparisons change scaffolds/context/settings; public tests postdate the paper. & The result compares the evaluated framework configurations. & Hold harness/settings fixed to attribute gains to the engine (B); execute matching fault trials to characterize paper-time behavior. \\
M8: Exploration \citep[Table~1, Sec.~3]{s17}. Timing combines snapshot and restore; microsecond native forks are proposed. & The measurement covers the combined operation. & Split snapshot/restore timing and measure an implemented native-fork prototype. \\
\bottomrule
\end{tabularx}\normalsize
\caption{Eight source-checked measurement cases and constructive next measurements. B identifies a prerequisite for the stronger inference; L identifies a portability restriction. Proposed decision questions are ours. Calculated ratios use printed times. DAMON is the Data Access Monitor; balloon free-page reporting returns unused guest pages to the host.}
\label{tab:measurements}
\end{table*}

\section{Measurement Boundaries and Useful Work}
\subsection{Readiness and Preparation}
Endpoint choice determines what a latency improvement means for the harness. Startup may end at acceptance, guest initialization, endpoint publication, health, first command, or task readiness. Firecracker's primary boot tests end at guest initialization with networking outside the timed path \citep{s18}. OpenSandbox's three same-node cached-resume samples, using a four-minute readiness-timeout override, report median runtime restore of 35.49\,ms and SDK readiness of 62.66\,s \citep{s15}. A harness should budget these as distinct stages.

Warm preparation moves work before demand. GKE reports first-command improvements after preparing warm capacity; the public probe times pod-name return \citep{s13,s14}. Releasing the executed run configuration would connect these two endpoints and make the headline reproducible.

Pricing introduces another boundary. Aries' analytical replay shows a lower modeled instance cost alongside a 4.9-fold modeled customer bill when snapshot charges apply; an idealized replay gives approximately threefold savings \citep[Sec.~4.3]{s07}. The report must identify whose resources or bill the optimization changes.

\subsection{Matching Evidence to the Decision}
Table~\ref{tab:measurements} separates observed results, supported conclusions, and the next measurement for a stronger decision. Its cases distinguish peak from integrated memory, framework layout from mechanism attribution, analytical billing from native measurement, and combined snapshot/restore from restore-only timing.

\paragraph{Worked decision: faster acquisition or cheaper evaluation.}
Sandman's warm pool reduces grading-acquisition delay and reserves 2.46 times the sandbox vCPU-hours, including idle. The ratio is the equal-weight mean across three pairs; steady-step improvement is inconclusive \citep[Sec.~5.4, App.~E]{s01}. Thus the latency decision has direct supporting evidence. Choosing a pool for lower cost per valid evaluation requires lifecycle resource totals joined to valid completions; cost-to-model-quality additionally requires repeated quality endpoints. Missing workloads limit portability (L), while missing decision-specific denominators or outcomes block those stronger conclusions (B). The record makes these different decisions explicit within one study.

\subsection{Valid Evaluations per Resource Unit}
An efficiency report should count usable outcomes and account for the environment's full recorded lifetime. A valid completion is usable under the declared task/evaluator or trainer contract; a valid evaluation of an unsuccessful patch still contributes one result. Report validity, task success/reward, and infrastructure status alongside each resource-specific rate. Compared policies share a clock/time origin, eligible identity set $I$, and fixed window $[t_0,t_1]$. Use
\[
\begin{aligned}
 \boldsymbol{a}(t)&=(a_{\rm CPU}(t),a_{\rm mem}(t),a_{\$}(t)),\\
 \boldsymbol{A}&=\int_{t_0}^{t_1}\boldsymbol{a}(t)\,dt+\sum_{j:\,s_j\in[t_0,t_1]}\boldsymbol{q}_j,\\
 V(t_1)&=\sum_{i\in I}\mathbf{1}[i\text{ valid and complete by }t_1],\\
 G_r(t_1)&=V(t_1)/A_r,\qquad A_r>0.
\end{aligned}
\]
The allocation/charge vector $\boldsymbol{A}=(A_{\rm CPU},A_{\rm mem},A_{\$})$ supplies component-specific denominators, $A_r=[\boldsymbol{A}]_r$. Entries of $\boldsymbol{a}(t)$ record allocated CPU capacity, memory, and monetary charge rate. A fee vector $\boldsymbol{q}_j$ booked at $s_j$ has zero CPU/memory entries. CPU-seconds, GiB-seconds, and dollars retain their own units. Report a monetary rate when $A_{\$}>0$; CPU/memory rates use their own positive denominators. Every identity counts at most once, while retries, failed attempts, preparation, idle reservations, and cleanup remain charged within scope.

\subsection{Incomplete Outcomes and Worked Accounting}
At cutoff $t_1$, an unfinished identity is right-censored for completion time and contributes zero observed completions by that cutoff. Its state and retained resources remain in the report alongside failure and deadline-ineligibility labels. An eventual-cost report extends observation through accepted work and cleanup, or records the unresolved tail explicitly.

\begin{table}[t]
\centering\small
\begin{tabular}{@{}lccc@{}}
\toprule Illustrative policy & Cold & Warm & Suspend \\\midrule
Valid / failed / pending & 3/0/1 & 4/0/0 & 2/1/1 \\
Allocated CPU-s & 12 & 20 & 8 \\
Allocated GiB-s & 10 & 20 & 8 \\
Charges (\$) & .012 & .020 & .014 \\
$G_{\rm CPU}$ (valid/CPU-s) & .25 & .20 & .25 \\
$G_{\rm mem}$ (valid/GiB-s) & .30 & .20 & .25 \\
$G_{\$}$ (valid/\$) & 250 & 200 & 142.86 \\\bottomrule
\end{tabular}\normalsize
\caption{Constructed accounting ledger for four eligible identities arriving at $0$, observed over $[-2,10]$ seconds; preparation is included.}
\label{tab:toy}
\end{table}

Table~\ref{tab:toy}'s constructed ledger shows the resulting trade-off. Four identities arrive at time 0; $t_0=-2$ includes preparation and $t_1=10$ is the cutoff. Warm produces four valid completions, versus three for Cold and two for Suspend, but has a lower valid-evaluation yield per CPU-second than Cold (.20 versus .25). Suspend matches Cold's .25 CPU yield with fewer completions and a lower monetary rate because its charges include .006 of operation fees. At cutoff, Cold retains 1\,GiB and Suspend .5\,GiB for pending identities whose completion times exceed 10\,s. This fixed-window account identifies both delivered results and the retained tail an eventual-cost comparison must follow. Event/allocation rows and recomputable arithmetic accompany the reproducibility package.

\begin{table}[t]
\centering\small
\begin{tabularx}{\columnwidth}{@{}p{.19\columnwidth}Y@{}}
\toprule Field & What an execution-environment report should record \\\midrule
Identity & Task/data, patch or trajectory ID; harness, image, verifier and parser versions. \\
State & Reset/fork domains, retained state and external effects; fresh/fresh repeat control. \\
Contract & Operation, reclamation owner/transfer, acknowledgement, failure window and postcondition; requested expiry and evidence for a retention bound. \\
Evidence & Specification, static code, test definition, executed trial or projection; configuration and denominator. \\
Resources & Preparation, active/idle/suspended allocation, retries, fees and cleanup tail, in separate units. \\
Outcomes & Unique valid results; success/reward; failed, cancelled, timed-out, missing or censored work; retained allocation. \\
\bottomrule
\end{tabularx}\normalsize
\caption{Checklist for reporting agent execution environments.}
\label{tab:reportchecklist}
\end{table}

\section{Implications for Agentic Software Engineering}
\subsection{State Restoration and Reuse}
Useful restoration covers the task's state boundary and the verifier's required starting conditions. Isolation supplies a separate security boundary: Firecracker depends on host/jailer/KVM/hardware assumptions \citep{s18}, while OpenSandbox distinguishes session separation from a kernel-exploit boundary \citep{s15}.

The systems make restoration scope concrete. BunshinRL reconstructs processes, memory, files, internal TCP and GUI state \citep{s04}. Planarian couples local restoration with supported mediated remote operations under tenant-isolation assumptions; compensation-only child branches have restricted proxy access \citep{s05}. CUA-Sandbox uses private-state bindings and fallback for unsupported mutable state \citep{s03}. Sandman's reuse checks compare recorded baseline state \citep{s01}. A reuse report should pair its restored/retained state domains with the verifier checks that assess the resulting task.

\subsection{Environment Drift and Verifier Instability}
An agent result is interpreted relative to its evaluation environment. For SWE-bench-style workflows, that includes repository revision, dependency image, setup commands, tests, verifier, and parser \citep{s28}. A reuse report should pin image digests, harness/evaluator revisions, task data, seeds, locale, relevant network dependencies, and intentionally retained state.

Benchmark maintenance shows the engineering consequences. SWE-bench Multimodal records unpinned Chrome changing on rebuild and parallelism-sensitive parsing failures \citep{s30}. In a historical SWE-bench Lite setup, \citet[App.~B.2]{s29} found flaky outcomes for 34 of 300 tasks, including 30 with gold patches. A fresh/reuse comparison should therefore include repeated fresh/fresh controls under matched configurations: these measure baseline verifier variation before interpreting a reuse effect. Keep validity, task success, timeout, infrastructure error, and parser failure as separate fields. AgentGym-RL's reset/concurrency fixes and exclusion of mutation-heavy WebArena tasks \citep{s10}, and HAL's environmental-barrier rubrics \citep{s09}, provide further source-grounded examples of execution conditions affecting usable outcomes.

\subsection{Interrupted Calls and Layered Responsibility}
Assign each operation an identity and a cleanup or reconciliation owner at the layer where its effect occurs. Fleet admission, sandbox creation, task-service writes, job status, and verifier completion have distinct postconditions. Agent Lightning reconciles job-control state through its gateway \citep{s12}. AgentFly defines scoped resource lifetimes and later orphan-cleanup test definitions \citep{s06}. AgentENV's abnormal Drop can return a network lease while daemon-owned writable devices follow another cleanup path \citep{s25}. Reports should therefore observe process exit, released slots, persistent-storage removal, and valid next-task state separately.

\subsection{A Reusable Evaluation Report}
Table~\ref{tab:reportchecklist} connects evaluation results to lifecycle and accounting conditions through six fields: identity, state, contract, evidence, resources, and outcomes. Each contains a concrete value or explicit unknown with a source/configuration/log locator.

Table~\ref{tab:workedchecklist} fills the fields for a constructed SWE-bench-style patch evaluation. Its 2 CPU/4\,GiB allocation over 12\,s gives 24 CPU-s and 48 GiB-s. The verifier completes at 10\,s, the patch is unsuccessful, and cleanup/state checks finish at 12\,s: one valid evaluation and zero successful tasks. Thus $G_{\rm CPU}=1/24$ and $G_{\rm mem}=1/48$ for the declared target-only window. The unresolved image digest is the field that blocks exact replay.

\begin{table}[t]
\centering\small
\begin{tabularx}{\columnwidth}{@{}p{.17\columnwidth}Y@{}}
\toprule Field & Filled SWE-bench-style patch-evaluation report \\\midrule
Identity & Task \texttt{T1}, candidate patch \texttt{P1}, base revision \texttt{R1}; harness \texttt{H1}, test verifier \texttt{V1}, JSON parser \texttt{J1}. These are example manifest IDs. Image tag \texttt{I1} has an unresolved digest, blocking exact replay. \\
State & Fresh container and writable layer for each attempt; apply \texttt{P1} to \texttt{R1}. Reset repository files and processes; allow no shared writable cache or external task service. Compare reuse against repeated fresh executions of the same patch under matched caps. \\
Contract & \texttt{create/run/cancel/delete}; register intent \texttt{T1-a1} before create. SDK owns identified cleanup; backend owns finite expiry. A create reply acknowledges an ID. Required postcondition: target absent and shared-state checks passed before reuse. Set lifetime to 600\,s; the retention bound remains unverified until cleanup is observed. \\
Evidence & Constructed event/allocation ledger. Keep create acceptance, ID receipt, cancellation, DELETE, absence read-back and verifier/parser logs under the same attempt ID. Record unresolved events explicitly. \\
Resources & Fixed target allocation: 2 CPU/4\,GiB over 0--12\,s, including 2\,s setup, 8\,s tests and 2\,s cleanup; allocated capacity-time: 24 CPU-s and 48 GiB-s. Report image preparation, shared services and fees separately. \\
Outcomes & At 10\,s: verifier completed, parser OK, evaluation valid, task unsuccessful. At 12\,s: target absence and shared-state checks confirmed; one unique valid completion, zero missing/pending identities. Thus $G_{\rm CPU}=1/24$ and $G_{\rm mem}=1/48$ for the declared target-only window. \\
\bottomrule
\end{tabularx}\normalsize
\caption{Worked application of Table~\ref{tab:reportchecklist}. All IDs, configuration and event values are illustrative. A valid unsuccessful patch contributes one usable evaluation; the unresolved image digest blocks exact replay.}
\label{tab:workedchecklist}
\end{table}

\section{Review Method and Closest Work}
\subsection{Source Selection and Checking}
We conducted a purposive, evidence-coded technical review, prioritizing concrete state/fleet mechanisms, lifecycle behavior, interpretable measurements, and conceptual overlap. Bounded search, citation expansion, and a competitor check identified 54 candidates at a November 13, 2026 source cutoff. We examined 23 in detail: 16 research papers, two focused long surveys, one partially accessible survey, and four technical packets. Another 28 supplied context and three were excluded. The 15 component rows draw on 12 papers and three packets; eight measurement cases were selected after reading to illustrate different inference boundaries.

Each assertion has a pinned version, locator, evidence type, conditions, and open fields. Model-assisted extraction was checked against primary sources; the authors verified 32 selected assertions. Specifications, inspected code or test definitions, source-author executions, our trials, and analytical projections remain distinct evidence types.

The reproducibility package\footnote{\url{https://github.com/LIUYOU2015/execution-contract-artifact}} contains the 251-entry ledger, source hashes and locators, corrections, and search history. \texttt{COHORT\_54.md} records selection decisions; the search record contains nine seeds, 16 initial queries, and 294 retrieval records including follow-ups. Foundational references added for interpretation sit outside the frozen cohort.

\subsection{Relationship to Existing Work}
Existing work supplies state taxonomies, lifecycle mechanisms, and evaluation guidance. Agent Harness covers component evidence, reset composition, recovery, configuration, and cost reporting \citep[Secs.~5.1, 6.2.8, 6.3.5]{s19}. Harness State Engineering develops a state taxonomy, lifecycle model, maturity model, and evaluation protocol \citep{s21}. Planarian compares local/remote state and restoration primitives \citep[Sec.~2.3]{s05}. Landscape covers environments and resource orchestration \citep[Sec.~5]{s20}; execution security is synthesized by \citet{s22}. Training Recipes discusses infrastructure/environment in its accessible taxonomy \citep{s23}; the practical catalog collects sandbox APIs and failures \citep{s24}.

Our unit of comparison is a specific engineering conclusion supported by an operation, failure window, measurement endpoint, and accounting boundary. The versioned record binds these fields to source evidence. Table~\ref{tab:measurements} shows how the evidence needed changes with the decision: choosing warm pools for faster acquisition differs from choosing them for lower cost per valid evaluation. The cancellation probe supplies a controlled observation of identifier-dependent cleanup and subsequent reclamation.

Sandman's provider retains create ownership, uses nonce read-back, and retries owned deletion \citep[Sec.~4.4, App.~F]{s01}. Its 4,000 stand-in trials cover 25 windows, 20 repetitions, four versions, and two Python versions; the final fix's 1,000 trials left no pod without an owner or deleted sentinel. Separately, 25 cluster checks (16 cancellation, nine error-path, including six injected client responses) left zero owned pods. Our probe follows a complementary implementation and lifetime boundary.

\section{Limitations and AI-Use Disclosure}
Our findings apply to the source versions and commits pinned in the November 13 review cohort. Training Recipes was partially accessible; relevant portions of Agent Harness and Landscape were inspected. The eight measurement cases are selected engineering examples.

The native study covers one Docker implementation and host, a live backend, and deterministic post-acceptance cancellation. Manual-lifetime retention is right-censored at the observation horizon. Capacity-time uses configured caps; utilization and billed charges require separate measurements. Create-intent reconciliation is a design recommendation awaiting controlled comparison. The resource ledger and filled checklist are constructed examples.

LLM-based assistants supported discovery, extraction, source checking, experiment implementation and analysis, drafting, figures, and internal review. Authors are responsible for the methods, evidence, interpretations, and submitted manuscript.

\section{Conclusion}
Across 15 execution components and eight measurement cases, versioned contract records connect engineering decisions to observed operations, state scopes, and accounting boundaries. The 18-trial main cancellation experiment measures one such boundary: SDK deletion follows ID delivery, while expiry or administration completes withheld-ID reclamation. A separate three-trial check records the SDK-default lifetime's behavior. The checklist joins valid evaluations, task outcomes, lifecycle events, and resource quantities for reproducible backend comparisons and harness reports.

\bibliography{references}
\end{document}